\newif\ifrevtex
\IfFileExists{revtex4-2.cls}{\revtextrue}{\revtexfalse}
\ifrevtex
  \documentclass[aps,prb,twocolumn,superscriptaddress,showpacs=false]{revtex4-2}
\else
  \documentclass[10pt,twocolumn]{article}
  \usepackage[margin=1.8cm]{geometry}
  \usepackage[numbers,sort&compress]{natbib}
  \usepackage{environ}
  \makeatletter
  \newcommand{\affiliation}[1]{\gdef\fb@affil{#1}}
  \newcommand{\email}[1]{\gdef\fb@email{#1}}
  \gdef\fb@abs{}
  \RenewEnviron{abstract}{\global\let\fb@abs\BODY}
  \let\fb@oldmaketitle\@maketitle
  \renewcommand{\@maketitle}{\fb@oldmaketitle
    \begin{center}\small\textit{\fb@affil}\\ \texttt{\fb@email}\end{center}
    \begin{quote}\small\fb@abs\end{quote}\vspace{1em}}
  \newenvironment{ruledtabular}{\par\footnotesize\setlength{\tabcolsep}{3pt}\centering}{\par}
  \newenvironment{acknowledgments}{\section*{Acknowledgments}}{}
  \usepackage{titlesec}
  \renewcommand{\thesection}{\Roman{section}}
  \titleformat{\section}{\centering\small\bfseries}{\thesection.}{0.5em}{\MakeUppercase}
  \titlespacing*{\section}{0pt}{3.0ex plus 0.6ex minus 0.2ex}{1.6ex plus 0.2ex}
  \usepackage[font=small,labelfont=normalfont,labelsep=period,justification=justified,singlelinecheck=false]{caption}
  
  \let\fb@title\title \renewcommand{\title}[1]{\fb@title{\large\bfseries #1}}
  \let\fb@author\author \renewcommand{\author}[1]{\fb@author{\normalsize #1}}
  \date{}
  \makeatother
\fi
\usepackage{amsmath,amssymb,graphicx,bm,xcolor}
\usepackage[colorlinks=true,allcolors=blue]{hyperref}

\newcommand{\nbo}{NbOCl$_2$}
\newcommand{\SM}{Supplemental Material}
\ifrevtex\newcommand{\tablegap}{\vspace{0.7\baselineskip}}\else\newcommand{\tablegap}{}\fi
\newcommand{\headgap}{\rule[-1.2ex]{0pt}{3.6ex}}

\begin{document}

\title{Polarization and stacking control chiral phonons in the van der Waals ferroelectric NbOCl$_2$}

\ifrevtex
\author{Juan M. Florez}
\email{jflorezu.docente@ucen.cl}
\affiliation{Facultad de Ingenier\'ia y Arquitectura, Universidad Central de Chile, Santa Isabel 1186, Santiago, Chile}
\author{Luis Alvarez-Thon}
\affiliation{Centro de Investigaci\'on en Ingenier\'ia de Materiales (CIIMAT), Facultad de Ingenier\'ia y Arquitectura, Universidad Central de Chile, Santa Isabel 1186, Santiago, Chile}
\author{Cristian Mill\'an}
\affiliation{Facultad de Ingenier\'ia y Arquitectura, Universidad Central de Chile, Santa Isabel 1186, Santiago, Chile}
\author{Sanber Vizcaya}
\affiliation{Grupo de Simulaciones, Departamento de F\'isica, Universidad T\'ecnica Federico Santa Mar\'ia, Valpara\'iso, Chile}
\author{Eric Su\'arez Morell}
\affiliation{Grupo de Simulaciones, Departamento de F\'isica, Universidad T\'ecnica Federico Santa Mar\'ia, Valpara\'iso, Chile}
\else
\author{Juan M. Florez$^{1}$, Luis Alvarez-Thon$^{2}$, Cristian Mill\'an$^{1}$, Sanber Vizcaya$^{3}$, and Eric Su\'arez Morell$^{3}$}
\email{jflorezu.docente@ucen.cl}
\affiliation{$^{1}$Facultad de Ingenier\'ia y Arquitectura, Universidad Central de Chile, Santa Isabel 1186, Santiago, Chile\\ $^{2}$Centro de Investigaci\'on en Ingenier\'ia de Materiales (CIIMAT), Facultad de Ingenier\'ia y Arquitectura, Universidad Central de Chile, Santa Isabel 1186, Santiago, Chile\\ $^{3}$Grupo de Simulaciones, Departamento de F\'isica, Universidad T\'ecnica Federico Santa Mar\'ia, Valpara\'iso, Chile}
\fi

\ifrevtex\date{\today}\fi

\begin{abstract}
Bulk \nbo\ is a polar and chiral van der Waals (vdW) ferroelectric whose handedness is selected by its in-plane polarization, and which coexists at room temperature with a centrosymmetric antipolar phase. However, how this chirality is expressed in the angular momentum carried by its phonons, and what controls it, remain to be established. Here, we use first-principles harmonic lattice dynamics with two exchange-correlation and dispersion schemes to calculate the phonon angular momentum along the polar axis. We find that (i) at the midpoint of the polar line it requires the coupling between layers, since it vanishes when the force constants between layers are removed, and a constrained 3\% compression of the stack increases its three low-frequency sums by 50--70\%; (ii) its sign follows the product of two independent binary structural variables, the polarization and the stacking sense of the Nb--Nb pairs, while a four-layer cell that mixes both senses lies only 0.06--0.07~meV per formula unit above the uniform stack and is polar but, in its ideal symmetry, achiral; (iii) the sums over groups of branches separated by gaps, $\sim10^{-2}\hbar$, are the first-order response of a nonchiral lattice to the inversion-odd part of the force constants and agree between the two schemes at the midpoint, whereas single modes carry on average only a few percent of what those groups could hold, a capacity close to $\hbar$, and reach a few tenths of $\hbar$ only near crossings ($0.34\hbar$ at a commensurate point); (iv) the angular momentum redistributed across the gap at 200~cm$^{-1}$ is approximately proportional to the polarization along the sampled path; and (v) in the antipolar phase the angular momentum is hidden, and the double chain that has the handedness of the polar crystal carries sums of only 9--25\% of the polar ones, with the opposite sign below 200~cm$^{-1}$. Within a linear superposition model, this difference is consistent with a substantial contribution induced on each polar unit by its neighbors.
\end{abstract}

\maketitle

\section{Introduction}

The angular momentum of phonons, which is carried by modes in which the atoms move on closed orbits~\cite{zhang2014,zhang2015,zhu2018}, has turned the lattice vibrations into an active degree of freedom of solids. Circularly driven phonons act on spins as effective magnetic fields that reach the tesla range~\cite{luo2023cef3}, they induce a magnetization in a nonmagnetic crystal~\cite{basini2024} and reverse that of a magnet placed on top of it~\cite{davies2024}, and the phonons of chiral materials generate spin currents under a temperature gradient~\cite{kim2023cpass}. In chiral crystals, the modes that propagate along a screw or polar axis are chiral in the strict sense, i.e., their angular momentum is parallel to the wave vector~\cite{ishito2023,juraschek2025review,huang2026quantifying}, and circularly polarized x rays have resolved them away from the zone center in quartz~\cite{ueda2023}. A symmetry-guided catalogue now classifies the phonon chirality of crystalline compounds across the space groups~\cite{yang2026catalogue}.

In these crystals, however, the sense of rotation is fixed by a handedness that is set at growth, whereas the applications above call for one that can be reversed in a given sample. Ferroelectrics offer this control. For a mode $\nu$ at wave vector $\mathbf{q}$, the angular momentum $\mathbf{L}_{\mathbf{q}\nu}$ is odd under time reversal while it is even under inversion, and therefore it vanishes for every non-degenerate mode of a centrosymmetric crystal, while the two inversion-related domains of a polar crystal carry opposite values at the same wave vector. Circular-dichroic resonant inelastic x-ray scattering resolved the phonon angular momentum of BaTiO$_3$ and its reversal with an electric field~\cite{grimes2026}, in triglycine sulfate the phonon chirality reverses with the polarization~\cite{han2026tgs}, and we have shown that uniaxial strain changes the symmetry class of the angular-momentum texture of BaTiO$_3$~\cite{florez2026bto}. With the coupling between polarization and phonon angular momentum established, the questions become quantitative: how large the angular momentum is for a given polarization, which of its measures is stable enough to be compared with a measurement, and whether the polarization is the only variable that controls its sign.

A second line of work concerns where the angular momentum resides. It can be hidden: units that lack inversion symmetry carry opposite values that cancel in a centrosymmetric arrangement, in analogy with hidden spin polarization~\cite{guan2020hidden}, as shown for ferroaxial chains~\cite{xie2026hidden} and for centrosymmetric layered materials~\cite{mukherjee2026layer}. Even where the mean value vanishes, rotational dynamics remains: the elements of the angular-momentum operator between different modes give fluctuations in the phonon vacuum of symmetric crystals~\cite{yi2026vacuum}, and the geometry of a crystal can sustain an equilibrium circulation of angular momentum between sites whose mean values are zero~\cite{yi2026geometry}. Moreover, layered crystals add the stacking as a variable, since the phonon chirality of sliding ferroelectrics and of twisted stacks depends on how the layers are registered~\cite{chen2023sliding,zhang2026moire,krisna2022moire}. For a polar crystal, this raises the question of how much of the angular momentum belongs to the polar unit itself and how much is induced on it by its neighbors, which requires a material in which the same polar unit is found isolated, aligned and anti-aligned.

The vdW oxyhalide \nbo\ is such a material. Its layers consist of NbO$_2$Cl$_4$ octahedra sharing Cl--Cl edges along $c$ and O corners along $b$~\cite{schnering1963,rijnsdorp1978,hillebrecht1997}, in which the Nb$^{4+}$ ions pair along $c$ in a Peierls distortion~\cite{jia2019,mohebpour2024,luo2026prx} and move off-center along the O--Nb--O chains, giving an in-plane polarization along $b$~\cite{jia2019,wu2022,guo2023}. The bulk structure, space group $C2$, is polar and chiral~\cite{fang2021}, whereas a single layer is polar but not chiral~\cite{jia2019}. Gutierrez-Amigo \emph{et al.} showed that the chirality emerges from an achiral $C2/m$ intermediate and that the sign of the polar mode selects the enantiomer~\cite{gutierrez2026,cardenas2025}. Recent experiments added a third state. Flakes contain, side by side at room temperature, the ferroelectric phase and an antipolar $C2/c$ phase, and the latter is converted into the former by 0.2\% of tension or by an in-plane field of about 20~kV/cm~\cite{hou2026,huo2026}. In addition, the lattice excitations of this family are being intensely studied as ferrons~\cite{gonzalez2026ferron,ye2026axial,bustamante2026ferronhall,pols2026}, including axial ferrons in which two polarization waves are made circular by their coupling~\cite{ye2026axial}.

These results define what a calculation of the phonons of \nbo\ has to answer. First, if the polar mode selects the enantiomer~\cite{gutierrez2026}, symmetry allows the phonons to carry an angular momentum that reverses with the polarization, but its magnitude and its distribution over the spectrum, i.e., what an experiment such as that of Ref.~\cite{grimes2026} would find in this crystal, are not known. Second, since the layer is not chiral, the handedness must enter through the stacking, which points to a variable that is independent of the polarization and whose energy scale decides whether a real crystal has a single handedness. Third, the antipolar phase is centrosymmetric, so that its angular momentum can only be hidden, and it has not been determined what a field that converts it into the ferroelectric phase does to that angular momentum. However, the stacking dependence and the spectral distribution of the phonon angular momentum of bulk \nbo\ remain to be established.

In this work, we calculate it from first principles for the polar, antipolar and parent phases of bulk \nbo, as well as for layers decoupled from each other, for compressed and re-registered stacks, and along a path that switches the polar distortion on and beyond its equilibrium value. Symmetry fixes the signs and the zeros. Our purpose is what it does not fix: how large the angular momentum is, which quantity is robust, where it comes from, how it depends on the polarization, and what the antipolar phase hides. We find that at the midpoint of the polar line the angular momentum requires the coupling between layers, that its sign follows the product of the polarization and the stacking sense, that the sums over groups of branches are a first-order response approximately proportional to the polarization, and that the antipolar phase hides a different distribution, resolved by chain. After the methods (Sec.~\ref{sec:methods}), we present the polar phase (Sec.~\ref{sec:polar}), the role of the stacking (Sec.~\ref{sec:stack}), the mechanism (Sec.~\ref{sec:mech}) and the antipolar phase (Sec.~\ref{sec:antipolar}).

\begin{figure*}[t]
\includegraphics[width=\textwidth]{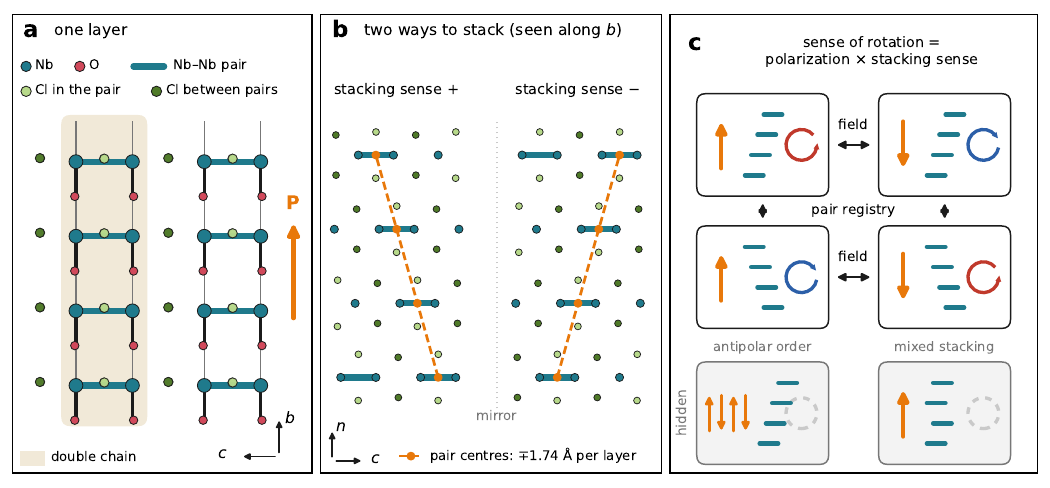}
\caption{\label{fig:struct}One layer, two ways to stack it, four states. (a) A layer of \nbo\ seen along its normal [PBE+D3(BJ)]. The Nb atoms pair along $c$ and are displaced along $b$ from the midpoint of their O neighbors (short bond thick, long bond thin), which gives the polarization $\mathbf{P}$. The shaded unit, one Nb--Nb pair with its two Nb--O chains, is the double chain. (b) The stack seen along the polar axis. In the crystal the pairs of each layer are shifted by $-1.74$~\AA\ with respect to those of the layer below, and in its mirror image by $+1.74$~\AA; the two stacks have the same energy and the same polarization. (c) The sense of rotation of the phonons on the polar axis (circular arrows) follows the product of the polarization (straight arrow) and the stacking sense (staircase). Bottom: the two ways of cancelling it, i.e., antipolar order inside the layers and a stack that mixes both senses.}
\end{figure*}

\section{Structures, symmetry and methods}
\label{sec:methods}

We use the setting in which the layers stack along $a$, the polarization and the twofold axis are along $b$, and the Nb--Nb pairs run along $c$, as shown in Fig.~\ref{fig:struct}(a). For the point group 2, the angular momentum of a mode with $\mathbf{q}\parallel b$ is parallel to $b$, i.e., a pure helicity that reverses with the polarization, while it vanishes for every non-degenerate mode of the antipolar phase ($2/m$) and of the centrosymmetric parent ($C2/m$). The mirror plane perpendicular to $c$ contains the polar axis and is a symmetry of the isolated layer but not of the stack. Therefore, any structure that has it gives $L_b=0$ on the line $\mathbf{q}\parallel b$. The mirror image of the crystal is a crystal with the same polarization and the opposite $L_b$, in which the Nb--Nb pairs of successive layers are shifted in the other sense [Fig.~\ref{fig:struct}(b)]. The handedness is thus the product of an axial and a polar vector along the same axis, the situation analyzed with multipole models in Ref.~\cite{xie2026hidden}.

Density-functional calculations are performed with the Vienna \emph{ab initio} simulation package (VASP), version 6.4.2~\cite{kresse1996,kresse1999}, using the projector augmented-wave method~\cite{blochl1994,kresse1999}, without spin polarization or spin-orbit coupling, a cutoff of 800~eV, and a $\Gamma$-centered $10\times10\times6$ mesh for the 8-atom primitive cell. The main scheme is PBE~\cite{pbe1996} with the D3 correction and Becke--Johnson damping~\cite{grimme2010,grimme2011bj}, hereafter PBE+D3(BJ), which reproduces the measured lattice parameters~\cite{ye2023} within 0.5\% and gives an Nb displacement of 0.133~\AA. The phonon calculations of the polar phase, i.e., both supercells, the three amplitudes of the polar distortion and the stacking direction, are repeated with PBEsol~\cite{pbesol2008} with zero-damping D3, hereafter PBEsol+D3(zero), the functional family of Ref.~\cite{hou2026}. The two schemes thus differ in the exchange-correlation functional and in the damping of the dispersion correction, and the relaxed structure of the second one has a 4.6\% smaller volume and a displacement of 0.101~\AA. The compressed stack, the registry cells and the phonons of the antipolar phase at finite wave vector are calculated with the main scheme only (the \SM\ lists every case). Force constants are obtained with Phonopy (version 4.13.0)~\cite{togo2015,togo2023jpcm,togo2023jpsj} in supercells that contain exactly the wave vectors $\tfrac12\mathbf{B}^*$ (32 atoms) and $\tfrac14\mathbf{B}^*$, $\tfrac34\mathbf{B}^*$ (64 atoms) on the polar axis, where $\mathbf{B}^*$ is the reciprocal-lattice vector along $b$, including the non-analytic term~\cite{pick1970,gonze1997}. The atoms are displaced by 0.01~\AA, and the 64-atom set of the main scheme is repeated with 0.005~\AA. The angular momentum of a mode is
\begin{equation}
\mathbf{L}_{\mathbf{q}\nu}= i\hbar\sum_{\kappa}\mathbf{e}_{\kappa,\mathbf{q}\nu}\times\mathbf{e}^{*}_{\kappa,\mathbf{q}\nu},
\label{eq:L}
\end{equation}
where $\mathbf{e}_{\kappa,\mathbf{q}\nu}$ is the normalized eigenvector on atom $\kappa$~\cite{zhang2014}, and the part carried by a unit restricts the sum to its atoms. We denote by $L_b$ its component along $b$ for a wave vector on the positive side of the polar line, in units of $\hbar$ per primitive cell, and all sums over modes are unweighted, i.e., they include no thermal occupation. To follow the dependence on the polar distortion, we place the atoms at the centrosymmetric positions plus a fraction $\lambda$ of the polar displacement in the relaxed polar cell ($\lambda=1$), and we obtain the polarization $P$ from the Berry phase~\cite{kingsmith1993,resta1994}. The structures with $\lambda\neq1$ are not in equilibrium, so that their force constants are local Hessians along a constrained path; all their modes are real at the midpoint of the polar line, where they are analyzed. The role of the stacking is tested by removing the force constants between layers, by relaxing a free layer (structure only), by a set with the rigid layers 0.20~\AA\ closer, and by two four-layer cells that differ in the pair registry. The antipolar phase is treated in a 64-atom cell. Further details, convergence tests and all numbers are given in the \SM.

\section{Angular momentum of the polar phase}
\label{sec:polar}

\begin{figure*}[t]
\includegraphics[width=\textwidth]{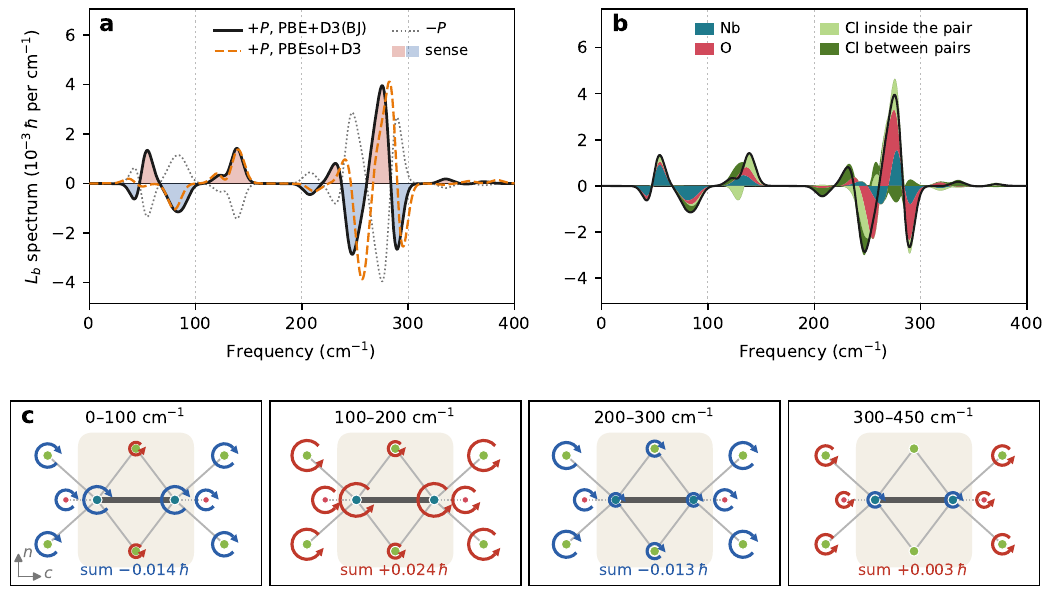}
\caption{\label{fig:hel}Phonon angular momentum along the polar axis, $L_b$, of ferroelectric \nbo\ at $\mathbf{q}=\tfrac12\mathbf{B}^*$. (a) Spectrum of angular momentum, i.e., the value of each mode broadened by a Gaussian of standard deviation $\sigma=6$~cm$^{-1}$, per primitive cell. Solid line and shading (red and blue for the two senses of rotation): $+P$ domain with PBE+D3(BJ); dashed: PBEsol+D3(zero); dotted: $-P$ domain. (b) The spectrum of (a) for PBE+D3(BJ), filled by the atoms that carry it. (c) Where the rotation sits, for the four frequency windows separated by the vertical lines in (a) and (b). Each atom of the double chain, seen along the polar axis, carries a circular arrow whose radius grows linearly with the angular momentum it holds in the window (largest: $0.0044\hbar$) and whose color is its sense. The two branches near 900~cm$^{-1}$ carry $10^{-4}\hbar$ or less.}
\end{figure*}

We first examine the midpoint of the polar line, $\mathbf{q}=\tfrac12\mathbf{B}^*$, which both supercells contain exactly. As shown in Fig.~\ref{fig:hel}(a), the statements of symmetry are verified to numerical precision with both schemes: the components perpendicular to $b$ are below $10^{-7}\hbar$, every mode changes sign between the two polar domains, and $\mathbf{L}$ vanishes at $\Gamma$ and at the zone boundary. The sense of rotation alternates from one frequency window to the next and the sum over all modes vanishes. Table~\ref{tab:win} lists the sums over four windows. The two schemes agree within $0.001\hbar$ in the 32-atom cells ($0.0013\hbar$ in the 64-atom cells), although the polar displacement of the second is 24\% smaller. A calculation with the main scheme on the structure of the second one shows that this agreement involves a compensation: the change of structure raises the two lowest sums by 12\%, and the change of scheme at that structure lowers them by 7--10\% (see the \SM). This agreement also holds atom type by atom type [Fig.~\ref{fig:hel}(b)], and the Cl atoms that link one Nb--Nb pair to the next carry as much as Nb, whereas those inside the pair carry little [Fig.~\ref{fig:hel}(c)].

\begin{table}[t]
\caption{\label{tab:win}Sums of $L_b$ ($10^{-3}\hbar$) over frequency windows (cm$^{-1}$) at $\mathbf{q}=\tfrac12\mathbf{B}^*$. Polar phase: 32-atom cells (the 64-atom cells agree within 0.3). The chain of the antipolar phase is the one that has the handedness of the polar crystal (64-atom cell); its last entry is the sum over 200--450~cm$^{-1}$, which is $-9.3$ for the polar phase.}
\tablegap
\begin{ruledtabular}
\footnotesize\setlength{\tabcolsep}{2pt}\renewcommand{\arraystretch}{1.3}
\begin{tabular}{lcccc}
\headgap & 0--100 & 100--200 & 200--300 & 300--450 \\
\hline
\rule{0pt}{3.0ex}Polar, PBE+D3(BJ) & $-14.3$ & $+23.7$ & $-12.6$ & $+3.3$ \\
Polar, PBEsol+D3(zero) & $-15.0$ & $+23.9$ & $-11.6$ & $+2.7$ \\
Layers 0.20~\AA\ closer & $-23.5$ & $+39.9$ & $-19.1$ & $+2.9$ \\
Antipolar, one chain & $+3.6$ & $-2.1$ & \multicolumn{2}{c}{$-1.5$ (200--450)} \\
\end{tabular}
\end{ruledtabular}
\end{table}

\begin{figure*}[tp]
\includegraphics[width=0.90\textwidth]{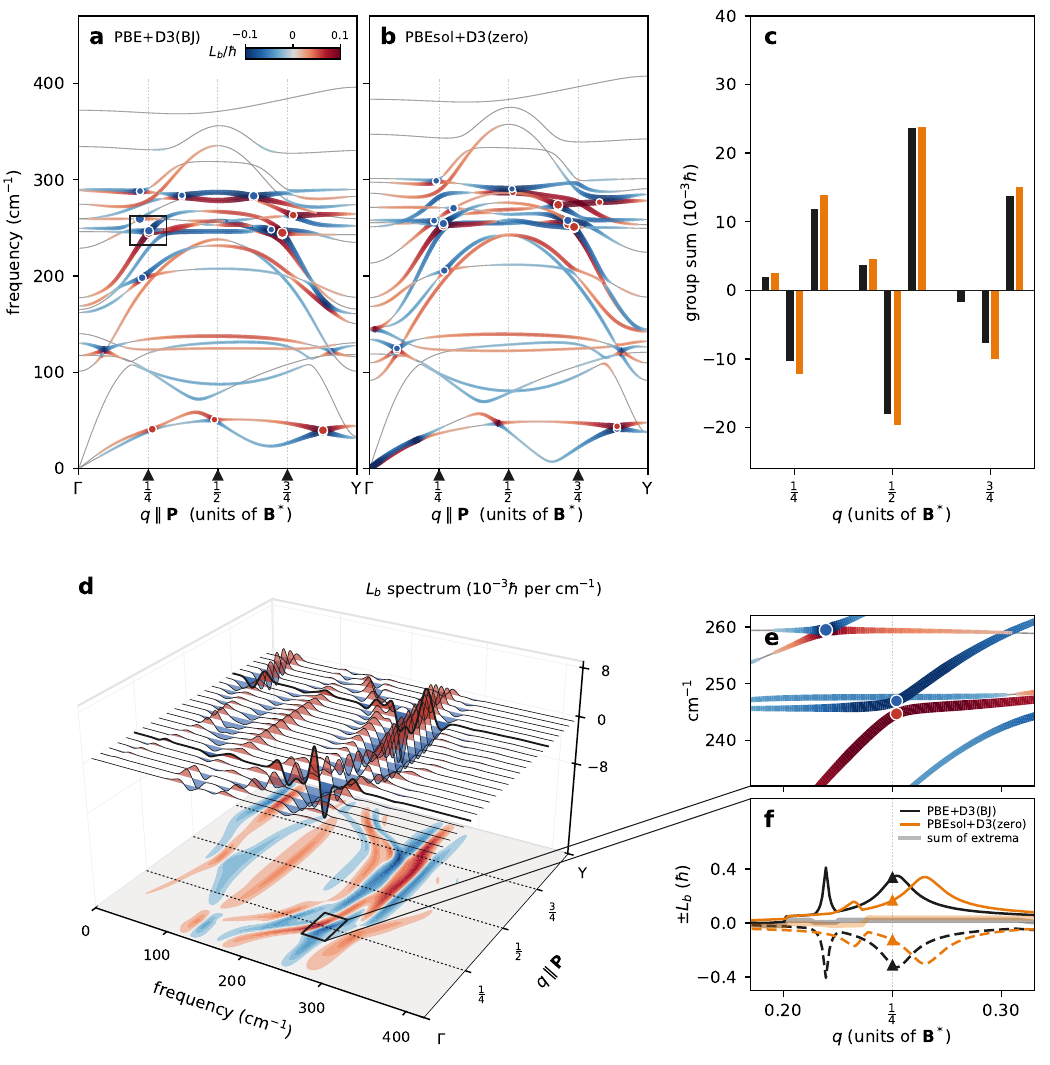}
\caption{\label{fig:line}Phonons on the polar axis. (a),(b) Branches along $\Gamma$--$Y$ with the two schemes, followed through their crossings. The band on each branch gives $L_b$ by its color and width, and the dots mark the local maxima of $|L_b|$ above $0.12\hbar$ (red and blue for the two senses). Triangles mark the wave vectors that the 64-atom cell contains exactly; the lines between them are interpolated, and the color of the two transverse acoustic branches below about $0.2\,\mathbf{B}^*$ in (b) is not significant (see text). (c) Sums of $L_b$ over the three lowest groups of branches separated by gaps, at the three exact wave vectors [black: PBE+D3(BJ); orange: PBEsol+D3(zero)]. (d) Spectral density of $L_b$ along the line with PBE+D3(BJ), i.e., the modes broadened by a Gaussian of standard deviation $\sigma=6$~cm$^{-1}$, drawn as ridges (heavier at the exact wave vectors) above its own map. The box is the one drawn in (a), and the two lines lead to its enlargements. (e) The crossing near $\tfrac14\mathbf{B}^*$. (f) Envelope of the group of branches around 250~cm$^{-1}$ on the interpolated lines: largest positive (solid) and negative (dashed) single-mode value, which do not belong to a fixed pair of branches, and the sum of these extrema (thick, light); triangles: values at the exact wave vectors.}
\end{figure*}

Single modes behave differently, as shown in Fig.~\ref{fig:line}. At $\tfrac14\mathbf{B}^*$ the branches at 244.3 and 246.7~cm$^{-1}$ carry $+0.34$ and $-0.31\hbar$ with PBE+D3(BJ), the largest values at the commensurate points of the polar line with the main scheme, whereas the same pair carries $+0.17$ and $-0.13\hbar$ with PBEsol+D3(zero). To understand this difference, we restrict the angular momentum and the frequencies to the two branches. In that subspace $L_b/\hbar$ is a $2\times2$ Hermitian matrix with trace $t$, which is the sum of the two modes and does not depend on how they mix, and with eigenvalues $t/2\pm C$. We call $C$ the capacity of the pair, i.e., the largest value beyond $t/2$ that a state of the subspace can carry. In the basis in which the traceless part of this matrix is $C\sigma_y$, the diagonal matrix of the two frequencies becomes $\bar\nu+(\Delta/2)\sigma_z+g\sigma_y$, where $\sigma_y$ and $\sigma_z$ are Pauli matrices, so that
\begin{equation}
L_\pm=\frac{t}{2}\ \pm\ C\,\frac{2g}{\sqrt{\Delta^2+4g^2}} ,
\label{eq:pair}
\end{equation}
where $L_\pm$ are the two single-mode values in units of $\hbar$, and $\Delta$ and $g$ are in cm$^{-1}$. Equation~(\ref{eq:pair}) is an exact re-expression of the two computed modes and not a prediction of them. Its content is the separation of scales: $\Delta$ is the frequency difference of the two states of that basis, which carry the same angular momentum $t/2$, and $g$ is the effective component of the frequency matrix that makes the modes circular. It is a property of the final two-mode subspace, not a bare coupling between two reference modes, and it vanishes identically for every pair when only the inversion-even part of the force constants is kept (Sec.~\ref{sec:mech}). The same algebra describes two polarization waves made circular by an imaginary coupling in the theory of axial ferrons~\cite{ye2026axial}, where the coupling has a different physical origin. A related mixing of nearly degenerate bands was invoked for moir\'e phonons~\cite{krisna2022moire} and observed at an avoided crossing in ZrSnS$_3$~\cite{muhammad2026zrsns3}. For this pair we find $C=0.41$, $\Delta=1.45$~cm$^{-1}$ and $g=0.94$~cm$^{-1}$ with PBE+D3(BJ), and $C=0.33$, $\Delta=4.07$~cm$^{-1}$ and $g=1.0$~cm$^{-1}$ with PBEsol+D3(zero). The effective coupling is therefore similar in the two schemes, while the splitting at the commensurate point is not, because the crossing between a steep branch and a group of flat ones [Fig.~\ref{fig:line}(e)] lies at $0.252\,\mathbf{B}^*$ in one case and at $0.264\,\mathbf{B}^*$ in the other. On the interpolated branches, the largest single-mode value of the group reaches $0.35$ and $0.34\hbar$ near the respective crossings [Fig.~\ref{fig:line}(f)], and it exceeds $0.1\hbar$ only within about $0.03\,\mathbf{B}^*$ of them. Other crossings of the interpolated lines give maxima of similar size in narrower intervals, up to $0.44\hbar$ (0.43 with the second scheme) near $\tfrac34\mathbf{B}^*$ [dots in Figs.~\ref{fig:line}(a) and \ref{fig:line}(b)]. These two maxima rely on the interpolation, and the values computed directly at $\tfrac14\mathbf{B}^*$ are 0.34 and $0.17\hbar$. Because the two branches are only 2.4~cm$^{-1}$ apart, their single-mode values and pair parameters respond to numerical details that leave the rest of the spectrum unchanged, as the comparison of the two supercells shows (see the \SM), whereas the sums over groups of branches do not. This sensitivity is precisely what Eq.~(\ref{eq:pair}) quantifies. Halving the atomic displacements separates the two kinds of quantity. For this pair, $t$ and $C$ are unchanged, $\Delta$ and $g$ become 1.58 and 0.92~cm$^{-1}$, and the two modes carry $+0.32$ and $-0.30\hbar$, while the window sums at the three exact wave vectors change by $0.003\hbar$ at most. In contrast, the effective coupling of the two transverse acoustic branches, 0.1--0.3~cm$^{-1}$ at $\tfrac12\mathbf{B}^*$ and $\tfrac34\mathbf{B}^*$, grows by a factor of 1.5--1.7 when the displacement is halved. Such a coupling is set by the resolution of the weak forces between layers and not by the crystal, and the single-mode values of this pair change by up to a factor of two, while their sum stays within $0.001\hbar$ (see the \SM).

More generally, at the midpoint the operator $L_b$ projected on the groups of branches at 0--100~cm$^{-1}$ (four modes) and 200--300~cm$^{-1}$ (eleven modes) has eigenvalues up to $0.99\hbar$, with mean magnitudes of 0.50 and $0.84\hbar$, while the modes of those groups carry on average 1--10\% and 3--4\% of these values, respectively, depending on the scheme, the supercell and the displacement amplitude (see the \SM). This capacity is not created by the polar distortion. With the inversion-even part of the force constants alone (Sec.~\ref{sec:mech}), for which every mode carries zero, the same projections give eigenvalues up to $1.00\hbar$ with mean magnitudes of 0.50 and $0.85\hbar$, and in the antipolar phase they also reach $1.00\hbar$. It resides in the elements of $L_b$ between different modes. Weighted by the frequency mismatch of the two modes, these elements give the angular-momentum fluctuations of the phonon vacuum of symmetric crystals~\cite{yi2026vacuum}; with the weight of that work, the even reference gives $0.42\hbar^2$ (0.51) at the midpoint, of which pairs of branches closer than 10~cm$^{-1}$ contribute less than 0.2\%. The fluctuations thus come from well-separated branches, whereas the polar distortion acts on the nearly degenerate ones, where it converts a few percent of the capacity into angular momentum of the modes. An effective coupling of $\sim1$~cm$^{-1}$ competes with splittings of several. The robust quantities are therefore the sums over groups of branches separated by gaps, which are traces over a subspace~\cite{mukherjee2026layer}: they are invariant under mixing within a fixed subspace and are less sensitive to perturbations when the group is isolated by sufficiently large gaps. Below 150~cm$^{-1}$, the two schemes agree within $0.003\hbar$ for every group at the three exact wave vectors [Fig.~\ref{fig:line}(c)]. However, in the complex of ten branches between 230 and 300~cm$^{-1}$ they agree at the midpoint only. For a wave vector along the stacking direction, where the component along $\mathbf{q}$ again lives in compensated pairs of up to $\pm0.4\hbar$, the sums are not robust between the schemes (see the \SM). As an indicative scale, the measured width of the ferroelectric Raman line of \nbo\ at the zone center, 3.2~cm$^{-1}$~\cite{huang2025thz}, is larger than the splitting of the pair at $\tfrac14\mathbf{B}^*$, 2.4~cm$^{-1}$ (0.30~meV), so that the two partners of such a pair need not be resolved in a measurement.

Figure~\ref{fig:line}(d) collects these facts in the signed spectral density of mechanical angular momentum, $S_L(q,\nu)=\sum_j L_{b,qj}\,G_\sigma(\nu-\nu_{qj})$, along the line ($0.04\le q/B^*\le0.96$), where $G_\sigma$ is a normalized Gaussian of standard deviation $\sigma=6$~cm$^{-1}$ (full width at half maximum 14~cm$^{-1}$, i.e., 1.8~meV). This broadening is illustrative and is not a calculated linewidth. Of the points sampled on the branches along $\Gamma$--$Y$, only 4--5\% carry more than $0.1\hbar$ and 1\% more than $0.2\hbar$ with either scheme, and they sit at the crossings marked in Figs.~\ref{fig:line}(a) and \ref{fig:line}(b). The exception is the pair of transverse acoustic branches of the second scheme below about $0.2\,\mathbf{B}^*$ [Fig.~\ref{fig:line}(b)]. Its values grow towards $\Gamma$, where they must vanish, which reveals a residual coupling of less than 0.1~cm$^{-1}$ in the interpolated force constants (see the \SM); we do not interpret them, and they cancel in the sum of the pair. The same branches of the main scheme behave likewise when the displacements are halved, whereas the rest of the line is unchanged. With this broadening, the pair at $\tfrac14\mathbf{B}^*$ is reduced to two adjacent lobes of opposite sign of about $5\times10^{-3}\hbar$ per cm$^{-1}$, whereas a single mode of $0.34\hbar$ would give $23\times10^{-3}\hbar$ per cm$^{-1}$, and with PBE+D3(BJ) the density stays within $\pm8\times10^{-3}\hbar$ per cm$^{-1}$ on the whole line. What survives, as the map on the floor of Fig.~\ref{fig:line}(d) shows, is a set of bands of alternating sign that follow the dispersion of the branches. We stress that $S_L$ is not a scattering cross section. A measured circular dichroism weights each mode with matrix elements that depend on the probe, and two partners of opposite angular momentum cancel in a measurement only to the extent that the probe couples to them similarly.

\section{Role of the stacking and the stacking sense}
\label{sec:stack}

\begin{figure*}[t]
\includegraphics[width=\textwidth]{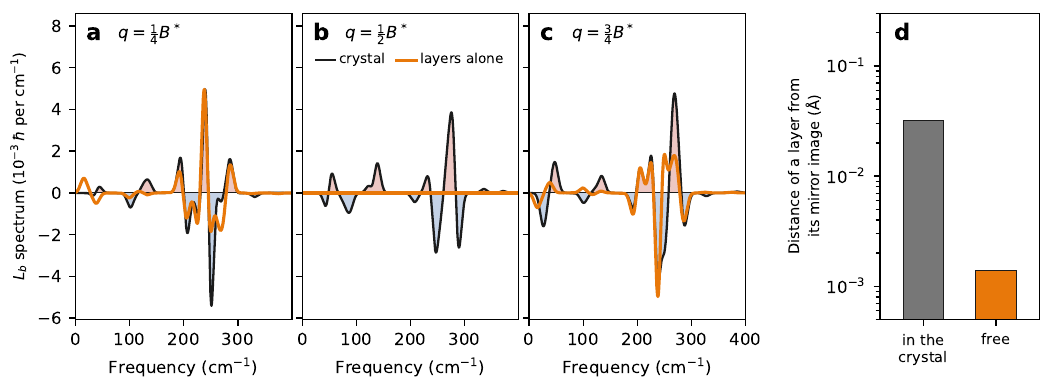}
\caption{\label{fig:stack}Role of the stacking [PBE+D3(BJ)]. (a)--(c) Spectral density of $L_b$ (modes broadened with $\sigma=6$~cm$^{-1}$) at three points of the polar line for the crystal (black line, shading by sense) and for the layers of the bulk structure with the force constants between them removed (orange; this is not the relaxed free layer). At the midpoint the decoupled layers carry nothing, while at $\tfrac14\mathbf{B}^*$ and $\tfrac34\mathbf{B}^*$ their part is equal and opposite. (d) Largest distance of an atom from the mirror image of its layer, in the crystal and for a relaxed free layer (a structural tolerance; the phonons of the free layer are not calculated).}
\end{figure*}

Having established which quantities are robust, we now ask where the angular momentum comes from. A layer taken from the relaxed crystal coincides with its mirror image in the plane perpendicular to $c$ within 0.03~\AA, and a layer relaxed in vacuum within 0.0014~\AA, with the same Nb displacement and Nb--Nb distance [Fig.~\ref{fig:stack}(d)]. To this accuracy, the polarization belongs to the layer and the chirality to the stack. When the force constants between layers are removed and the acoustic sum rule is restored, the angular momentum at the midpoint vanishes for every mode with both schemes, as shown in Fig.~\ref{fig:stack}(b). The reason is that $\tfrac12\mathbf{B}^*$ is the zone boundary of a single layer, a time-reversal-invariant point. This test therefore shows that at the midpoint the angular momentum requires the coupling between layers, and it does not show by itself that the layer is achiral. Away from the midpoint, the decoupled layers give a part that is exactly odd about it and reaches $0.16\hbar$ in a single mode at $\tfrac14\mathbf{B}^*$ and $\tfrac34\mathbf{B}^*$, due to the 0.03~\AA\ by which the neighbors deform each layer [Fig.~\ref{fig:stack}(a),(c)]. Both the direct interaction between layers and this small stacking-induced distortion thus contribute there. For an ideal mirror-symmetric layer, $L_b$ vanishes on the whole line by symmetry; for the relaxed free layer this is inferred from its structure and not from a phonon calculation. Moreover, the dependence on the layer distance is strong. With the rigid layers 0.20~\AA\ closer (3.2\%), a constrained deformation that costs 8.9~meV per formula unit, the three window sums below 300~cm$^{-1}$ grow by 64, 68 and 52\%, respectively, while the fourth decreases by 12\% (Table~\ref{tab:win}). This suggests that pressure along the stacking direction is a sensitive control of the phonon angular momentum of this crystal, although the test is not a pressure coefficient.

By symmetry, the two stacking senses have the same energy and polarization and opposite $L_b$ for every mode at a given wave vector, so that the sign of the angular momentum is governed by two independent binary structural variables and follows their product [Fig.~\ref{fig:struct}(c)]. They control the sign in this structural sense only, since we calculate neither a switching path nor a barrier for either of them. In the language of Ref.~\cite{gutierrez2026}, the stacking sense is the choice between the two arms of the zone-boundary mode of the high-symmetry structure, the variable complementary to the sign of the polar mode that their work followed. To estimate the energy scale of a change of sense inside a crystal, we use a four-layer cell in which the registry is reversed in half of the stack. After relaxation of the ions at fixed cell, this mixed-registry cell lies 0.065~meV per formula unit above the uniform stack, and 0.063~meV when both cells are recalculated with a cutoff of 1000~eV, which corresponds nominally to 0.15--0.16~mJ/m$^2$ per boundary. This is the excess energy of a cell with two boundaries at fixed cell, obtained with the main scheme, and it is neither an activation barrier nor the energy of an isolated boundary. Its message is its scale: the mixed-registry configuration has a fixed-cell excess energy below 0.1~meV per formula unit relative to the uniform stack, well below the 0.54~meV that separates the polar and antipolar orders with the same scheme (Sec.~\ref{sec:antipolar}), and in line with the nearly degenerate, flat energy landscape reported for the polar orders of this compound~\cite{hou2026}. The mixed cell keeps the Nb displacement of the crystal in every layer (0.132--0.134~\AA) and has space group $Pma2$ within 0.003~\AA. In the ideal $Pma2$ structure a glide plane that contains the polar axis makes $L_b$ vanish on the polar line, so that symmetry permits a polar and achiral mixed stack; its phonons are not calculated. Therefore, a change of the pair registry between layers reverses the phonon angular momentum at fixed polarization, and the small excess energy of the mixed cell indicates that regions of both senses may coexist in a crystal, in which case a single polar domain would show a reduced or vanishing signal. A measurement that is sensitive to the sign of the phonon angular momentum, together with the polarization, would then be a probe of the stacking sense.

\section{Mechanism: response to the polar part of the forces}
\label{sec:mech}

\begin{figure*}[t]
\includegraphics[width=\textwidth]{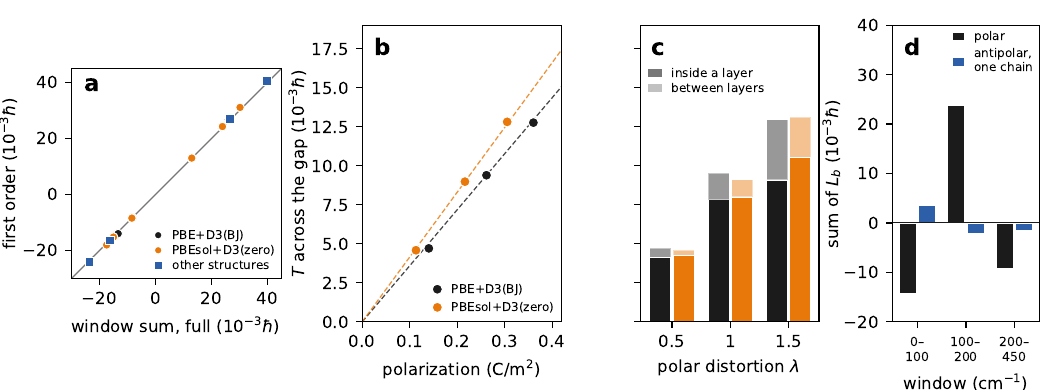}
\caption{\label{fig:mech}Mechanism, at the midpoint of the polar line. (a) Sums of $L_b$ over the windows 0--100 and 100--200~cm$^{-1}$ from first-order perturbation theory in the inversion-odd part of the force constants, against the full calculation, for eight structures: three amplitudes of the polar distortion with each scheme (circles), PBE+D3(BJ) on the PBEsol+D3(zero) structure, and the compressed stack (squares). (b) Angular momentum $T$ redistributed across the gap at 200~cm$^{-1}$ against the Berry-phase polarization of the same structures ($\lambda=0.5$, 1, 1.5) with the two schemes; dashed: proportionality through the equilibrium point of each. (c) First-order contributions to $T$ of the odd forces inside a layer (dark) and between layers (light) for the two schemes (black, orange); their sum is the first-order value, within about 2--3\% of the full one. (d) Sums over the same frequency windows for the polar phase and for the double chain of the antipolar phase that has the handedness of the polar crystal.}
\end{figure*}

To get further insight into the origin of these numbers, we use the parent structure as a reference. We split the force constants of each structure into the part $\Phi^{\rm e}$ that is even under the inversion of the centered structure and the odd rest $\Phi^{\rm o}$, with no adjustable quantity. With $\Phi^{\rm e}$ alone every mode has $L_b=0$ to $10^{-14}\hbar$, while reversing $\Phi^{\rm o}$ reverses every sum exactly, in accordance with the symmetry content of such decompositions~\cite{moseni2022,xie2026hidden} and with the origin of the angular momentum of crystals with broken inversion and time-reversal symmetry in their force constants~\cite{coh2023}. The angular momentum of \nbo\ is thus the response of a nonchiral lattice to the polar part of the forces. To first order in $\Phi^{\rm o}$, the sum over a group of branches $W$ that is separated from the rest by gaps is
\begin{equation}
\sum_{n\in W}L_n \simeq 2\,{\rm Re}\sum_{n\in W}\sum_{m\notin W}\frac{\langle n|L_b|m\rangle\langle m|D^{\rm o}|n\rangle}{\omega_n^2-\omega_m^2},
\label{eq:pt}
\end{equation}
where $|n\rangle$ and $\omega_n$ are the modes and frequencies of the dynamical matrix $D^{\rm e}$ of $\Phi^{\rm e}$, $D^{\rm o}$ is the dynamical matrix of $\Phi^{\rm o}$, and the terms with both modes inside $W$ cancel exactly. Equation~(\ref{eq:pt}) is the first-order change of ${\rm Tr}(P_WL_b)$, where $P_W$ is the projector onto the group, and it holds as long as the group does not exchange branches with its neighbors when $\Phi^{\rm o}$ is switched on. This is the case here: the groups at 0--100 and 100--200~cm$^{-1}$ contain four and three branches with either part of the force constants, and they are separated from each other and from the complex above by gaps of 38--42 and 69--72~cm$^{-1}$ in the even spectrum of the two schemes. As shown in Fig.~\ref{fig:mech}(a), Eq.~(\ref{eq:pt}) reproduces the sums below 200~cm$^{-1}$ within 1--5\% for eight structures. Moreover, when the odd part is scaled, $D^{\rm e}+sD^{\rm o}$, the two sums are odd in $s$ to numerical precision and their cubic term is 2\% of the linear one at $s=1$ (see the \SM). Two exact relations accompany this first-order result. The frequency moments $\sum_nL_n\omega_n^{2}$ and $\sum_nL_n\omega_n^{4}$ over all modes equal ${\rm Tr}(L_bD^{\rm o})$ and ${\rm Tr}(L_b\{D^{\rm e},D^{\rm o}\})$, respectively, so that, at fixed $\Phi^{\rm e}$, they are strictly linear in $\Phi^{\rm o}$ whatever its size, and at the midpoint the forces inside a layer alone contribute to neither of them. Equation~(\ref{eq:pt}) also explains why the sums are robust and the single modes are not: the denominators of the former are gaps of several tens of cm$^{-1}$, whereas those of the latter are splittings of a few. In the dense complex above 200~cm$^{-1}$, on the other hand, first order is no longer sufficient.

\begin{table}[t]
\caption{\label{tab:T}Polarization $P$ (C/m$^2$) and angular momentum $T$ ($10^{-3}\hbar$) redistributed across the gap at 200~cm$^{-1}$ at $\mathbf{q}=\tfrac12\mathbf{B}^*$, against the amplitude $\lambda$ of the polar distortion.}
\tablegap
\begin{ruledtabular}
\footnotesize\setlength{\tabcolsep}{9pt}\renewcommand{\arraystretch}{1.3}
\begin{tabular}{ccccc}
\rule{0pt}{2.8ex} & \multicolumn{2}{c}{PBE+D3(BJ)} & \multicolumn{2}{c}{PBEsol+D3(zero)} \\
\headgap$\lambda$ & $P$ & $T$ & $P$ & $T$ \\
\hline
\rule{0pt}{3.0ex}0.5 & 0.140 & 4.7 & 0.113 & 4.6 \\
1 & 0.261 & 9.4 & 0.216 & 9.0 \\
1.5 & 0.360 & 12.8 & 0.305 & 12.8 \\
\end{tabular}
\end{ruledtabular}
\end{table}

Because the sum over all 24 modes vanishes identically, $L_b$ being a traceless operator, the structure is characterized by one number, the angular momentum $T$ carried by the seven modes below the gap between 138 and 208~cm$^{-1}$, which is the opposite of that of all the modes above. $T$ is an unweighted redistribution of spectral weight across the gap, and neither a rate nor a thermal average. Table~\ref{tab:T} lists $T$ and the magnitude of the Berry-phase polarization along the polar path. As shown in Fig.~\ref{fig:mech}(b), $T$ is approximately proportional to the polarization at the three sampled amplitudes, up to 1.4 times the equilibrium value $P_s$, within 7\% and 3\% for the two schemes, respectively. The ratio $T/P$, 0.036 and 0.042~$\hbar$\,m$^2$/C, depends on the structure, i.e., the proportionality holds along the polar path of each scheme. Individual windows are less simple, because the distortion also redistributes the angular momentum on each side of the gap. Between $\lambda=1$ and 1.5 the lowest window decreases by 7\% with PBE+D3(BJ), while it grows by 16\% with PBEsol+D3(zero). For perovskite BaTiO$_3$, a zone-averaged magnitude was reported to level off at about half of the equilibrium displacement~\cite{moseni2022}. The two results concern different quantities in different classes of ferroelectrics, and whether they share a mechanism is an open question that the comparison raises. Dividing $\Phi^{\rm o}$ into the forces inside a layer and between layers gives two additive first-order contributions to $T$ at equilibrium, 0.008 and $0.002\hbar$ with the main scheme and 0.008 and $0.001\hbar$ with the second [Fig.~\ref{fig:mech}(c)], i.e., the odd forces inside a layer account for more than 80\% of $T$, and this division is unchanged to four decimals under the three assignments of the self terms that we tested. Since both contributions are evaluated with the even dynamical matrix of the bulk, the first one is not the angular momentum of an isolated layer; at the midpoint the decoupled layers carry none (Sec.~\ref{sec:stack}). Finally, the compressed stack, whose layers are rigid, gives $T=0.0164\hbar$, with the two contributions larger by factors of 1.8 and 1.4, respectively. This is consistent with the odd forces inside a layer needing the coupling between layers, through the even part, to produce angular momentum.

The first-principles force constants also contain a component that central forces do not have. The block of $\Phi$ that couples two different atoms $i$ and $j$ has a part antisymmetric in the Cartesian indices, of the form $\mathbf{d}_{ij}\cdot(\mathbf{u}_i\times\mathbf{u}_j)$ for displacements $\mathbf{u}$, which is allowed when the midpoint of the bond is not a center of inversion. A staggered coupling of this form is one ingredient of the equilibrium circulation of angular momentum between sites proposed in Ref.~\cite{yi2026geometry}, and its size in a given material has to come from a calculation. In \nbo, the component of $\mathbf{d}_{ij}$ along $b$ is largest on the four Nb--Cl bonds, 0.39--0.66~eV/\AA$^2$ (0.45--0.70 with the second scheme), i.e., 6--15\% of the norm of the symmetric part of the same block, with opposite signs for the Cl on the two sides of the Nb plane. It belongs to $\Phi^{\rm e}$, since its inversion-odd part is below 0.007~eV/\AA$^2$ on every bond, and the antipolar phase has the same pattern, with values within 10\%. This component is therefore a property of the nonchiral reference, common to the parent, polar and antipolar structures, and by itself it gives no angular momentum to any mode. Conversely, the part of $\Phi^{\rm o}$ that is symmetric in the Cartesian indices accounts for 96\% (103\%) of the first-order value of $T$ (see the \SM). The mean angular momentum of the modes of the polar phase and the antisymmetric intersite couplings are thus carried by different parts of the force constants.

\section{Antipolar phase}
\label{sec:antipolar}

We now turn to the antipolar phase, in which the polar displacements of neighboring double chains alternate along $c$. The parent structure is unstable at the zone center against a polar mode [$129i$~cm$^{-1}$; $87i$ with PBEsol+D3(zero)] and against an antipolar arrangement inside the Nb--Nb pair ($85i$; $44i$). The relaxed ferroelectric and antipolar phases lie 13.27 and 12.73~meV per formula unit below it (5.07 and 4.94), so that reversing every second double chain costs 0.54~meV per formula unit with PBE+D3(BJ) and 0.13 with PBEsol+D3(zero). A field of 20~kV/cm acting on $P_s$ supplies 0.26~meV (0.21), i.e., the order of the energy that separates the two phases~\cite{huo2026}; this is a comparison of scales and not a coercive field. The antipolar phase is dynamically stable at the zone center with both schemes.

In the antipolar phase every mode has zero angular momentum, i.e., below $10^{-13}\hbar$ in our 64-atom cell. However, resolved by double chain, i.e., summed over the two Nb, the two O and the two Cl that bridge the pair, it does not vanish: the two chains of the cell carry equal and opposite values of up to $0.077\hbar$ in a single mode, which are comparable to the single-mode values of the polar phase at the same wave vector. This is hidden angular momentum in the sense of Refs.~\cite{xie2026hidden,mukherjee2026layer}, here in a phase that a field converts into the polar one. It is a mean value resolved by unit, and thus distinct from the fluctuations~\cite{yi2026vacuum} and from the circulation between sites~\cite{yi2026geometry} that remain when the mean vanishes on every unit. We identify the chain that has the handedness of the polar crystal through the sign of $\mathbf{P}\cdot(\mathbf{s}\times\mathbf{n})$, where $\mathbf{s}$ is the shift of the pairs of the next layer and $\mathbf{n}$ is the layer normal. As listed in Table~\ref{tab:win} and shown in Fig.~\ref{fig:mech}(d), its sums over the same frequency windows are only 9--25\% of those of the polar phase in size, and they have the opposite sign below 200~cm$^{-1}$. Inside the chain, Nb and O carry values of the same sign as in the polar phase, about half as large for Nb and nearly as large for O, while the Cl that bridge the pair carry about ten times more than in the polar phase, with the opposite sign to Nb and O, so that the three nearly cancel (see the \SM). The Cl between pairs, which are shared by two chains, carry exactly zero. In the polar phase these shared Cl are counted once per chain, so that the chain is the primitive cell; without them the ratios are 13--39\%. We note that the windows are compared by frequency and are not matched groups of branches, since they contain 9, 6 and 29 modes for the two chains of the antipolar cell, against 4, 3 and 15 for the polar one.

The approximate linearity found above suggests a simple reading of this difference. If the response of a chain is written as the sum of a part due to its own polar displacement and a part due to the chains that are reversed in the antipolar phase, the two parts are $-0.005$ and $-0.009\hbar$ in the lowest window, and $+0.011$ and $+0.013\hbar$ in the next, i.e., in these two windows 54--63\% of the polar value would be induced by the neighbors (57--70\% without the shared Cl). This decomposition assumes that the response to the staggered pattern is linear, with the same coefficients and comparable groups of branches as for the uniform one, which the linearity along the uniform path does not establish. With this caveat, the difference between the two phases is consistent with a substantial neighbor-induced contribution. In such a picture, a field that converts the antipolar phase into the polar one would not simply uncover a hidden polar value, since it would also change the value on each chain by aligning its neighbors. We have not calculated the switching itself.

\section{Conclusions}
\label{sec:concl}

We have performed first-principles structural and harmonic lattice-dynamics calculations of the polar, antipolar and parent phases of the vdW ferroelectric \nbo, supplemented by calculations on selected decoupled, compressed and mixed-registry stacks, in order to determine the angular momentum of its phonons along the polar axis. The polar phase is treated with two exchange-correlation and dispersion schemes, whereas the chain-resolved analysis of the antipolar phase and the compressed and mixed-registry stacks use the main one. We have shown that (i) the chirality of the crystal is weakly expressed in its lattice dynamics, with hundredths of $\hbar$ per group of branches out of a capacity close to $\hbar$, because each layer is mirror symmetric within 0.03~\AA. At the midpoint of the polar line the angular momentum requires the coupling between layers, while away from it the small stacking-induced distortion of the layers also contributes, and effective couplings of the order of 1~cm$^{-1}$ between nearly degenerate branches make the motion circular. Furthermore, (ii) the sums over isolated groups of branches are a first-order response to the inversion-odd part of the force constants, approximately proportional to the polarization at the sampled amplitudes, and the three low-frequency sums increase by more than half under a constrained 3\% compression of the stack. Moreover, (iii) the sign is set by two binary structural variables, the polarization and the pair registry between layers, and a four-layer cell that mixes both senses lies 0.06--0.07~meV per formula unit above the uniform stack in our fixed-cell calculation; and (iv) in the antipolar phase the angular momentum is hidden, with sums on each double chain that differ in size and sign from the polar ones, which is consistent, in a linear superposition model, with a substantial contribution induced by the neighbors. These results complement the selection of the handedness by the polar mode~\cite{gutierrez2026,cardenas2025} and the hidden angular momentum of fixed centrosymmetric structures~\cite{xie2026hidden,mukherjee2026layer}, and they give first-principles values, for one material, of two quantities that enter recent theories of the rotational dynamics of centrosymmetric crystals~\cite{yi2026vacuum,yi2026geometry}: the capacity of the groups of branches, which is the same with and without the polar distortion, and the antisymmetric part of the force constants between atoms.

For experiments, the spectral density of Fig.~\ref{fig:line}(d) predicts signs that alternate between frequency regions, with large single-mode values near crossings such as the one near $\tfrac14\mathbf{B}^*$ and 250~cm$^{-1}$ (31~meV). This density is not a scattering cross section. The contrast seen by a momentum-resolved probe such as circular-dichroic x-ray scattering~\cite{ueda2023,grimes2026} depends on mode-specific matrix elements, linewidths and resolution, and if the probe couples similarly to two unresolved partners, their opposite values reduce the net contrast. Conventional Raman scattering probes the zone center, where $L_b$ vanishes for the non-degenerate modes of this crystal. What symmetry fixes, and a measurement on the polar line could test, is the reversal of the underlying spectral density of mechanical angular momentum between opposite polar domains and between the two stacking senses, and its absence in the antipolar stripes of flakes that contain both phases~\cite{hou2026,huo2026}. These are predictions for the ideal phases and not calculations of a switching process. Our statements are limited to the harmonic lattice dynamics of the ideal phases. A treatment of the switching under a field, of the thermal response and of the acoustic limit would require calculations beyond the present ones, and the sums off the polar axis depend on the exchange-correlation scheme. Finally, the same analysis can be applied to NbOBr$_2$ and NbOI$_2$, in which the ferron has been measured, and to other layered ferroelectrics whose polar unit is achiral and whose handedness is set by the stacking.

\begin{acknowledgments}
E.S.M. and S.V. acknowledge financial support from Proyecto Interno USM 2026 PI\_LIR\_26\_12. J.M.F. and C.M. thank support from Departamento de Ciencias B\'asicas, Universidad Central de Chile. L.A.T. thanks Centro de Investigaci\'on en Ingenier\'ia de Materiales (CIIMAT).
\end{acknowledgments}

\paragraph*{Data availability.} The settings needed to reproduce the calculations are given in the Supplemental Material. The relaxed structures, the forces of all displaced configurations, the frequencies and angular momenta of all modes at the commensurate wave vectors, and the analysis scripts are available from the corresponding author upon reasonable request.

\paragraph*{AI disclosure.} The authors used Claude (Fable 5.2 and Opus 5.5, from Anthropic) to assist with workflow scripts for the calculations, data processing, figure preparation and language editing. The authors designed the study, checked all calculations, results and references, and take full responsibility for the content.

\bibliography{nbocl2_v14_1228}

\end{document}